# Time-resolved core-resonant self-diffraction spectroscopy: a perspective

L. Foglia[1], N. Agarwal[1], D. Engel[2], D. Fainozzi[1,3], M. Krstulovic[1], G. Kurdi[1], G. De Ninno[1,4], C. Masciovecchio[1], A. Milloch[1], C. von Korff Schmising[2] and F. Bencivenga[1]

*1. Elettra Sincrotrone Trieste SCpA, Strada Statale 14 - km 163,5 34149 Basovizza, Trieste, Italy*
*2. Max-Born-Institut für Nichtlineare Optik und Kurzzeitspektroskopie, Max-Born-Straße 2 A, 12489 Berlin, Germany*
*3. Institute of Applied Physics, University of Bern, Sidlerstrasse 5, 3012 Bern, Switzerland*
*4. Laboratory of Quantum Optics, University of Nova Gorica, Nova Gorica 5001, Slovenia*

**Abstract:** Core-resonant self-diffraction (SD) spectroscopy at extreme ultraviolet wavelengths was recently reported as a novel and promising spectroscopic tool. Here we propose its time-resolved extension, in which the delay between the two pulses probes the coherence of core excitations. As a first test, we report time-resolved SD traces at the Fe $M_{2,3}$ edge. The traces are dominated by the pulse autocorrelation but show an asymmetry that arises from both the experimental geometry and the material response. Building on this analysis, we identify the requirements to isolate the material response and the constraints that phase matching, absorption and pulse-front tilt impose when moving to shorter pulses and to soft and hard X-rays. This defines a route towards resonant X-ray photon echo, which would distinguish homogeneous from inhomogeneous broadening at core resonances, a distinction inaccessible to linear spectroscopy.

In the context of wave mixing at extreme ultraviolet (EUV) and X-ray photon energies, the advent of free electron lasers (FELs) and the development of high harmonic generation (HHG) sources were considered as disruptive as the invention of the laser had been for the optical regime. Extending nonlinear optical methods to the short-wavelength range provides, as an immediate consequence, element selectivity both in the excitation and in the probe processes and expands the accessible exchanged momentum and energy range. In addition, short-wavelength excitations are localized on the atoms, to the point that symmetry conditions on the nonlinear optical susceptibility tensors could even get modified, leading to unexplored phenomena.

Wave-mixing signals are generated from the nonlinear polarization arising from the coupling of two or more input fields through the material susceptibility, under moderate to intense laser excitation. These processes are commonly classified in increasing orders of the susceptibility tensor $\chi^{(N)}$, which correspond to the expansion coefficients of the polarization in powers of the external electric field amplitude. Among the nonlinear terms, the third-order susceptibility $\chi^{(3)}$ is the lowest-order contribution to be allowed by symmetry, within the dipole approximation, in any crystalline material, leading to the so-called four-wave mixing (FWM) interactions. Stimulated Brillouin scattering, coherent Raman scattering, transient grating (TG) spectroscopy, multidimensional spectroscopy or photon echo are all examples of experimental techniques based on FWM interactions. Figure 1a) shows the general schematic of FWM, where three non-collinear electromagnetic fields of frequencies $\omega_{1,2,3}$, momentum $k_{1,2,3}$ and polarization $p_{1,2,3}$ interact with the sample and generate a fourth field of frequency $\omega_4$ and polarization $p_4$ propagating along a direction defined by $k_4$, where $\omega_4$, $p_4$ and $k_4$ are related to the input field parameters. The three incident fields can be delayed with respect to each other, as indicated in the bottom panel by $\Delta t_{1,2}$ and $\Delta t_{2,3}$, where $\Delta t_{i,j}$ is positive when pulse i arrives before pulse j. A negative time delay corresponds to an inverted arrival order of the two pulses. The delay $\Delta t_{3,4}$ indicates the time between the third interaction and the signal emission. Clearly, FWM processes can be very diverse, depending on the combination of $\omega_i$, $k_i$, $p_i$ and $\Delta t_{i,j}$.

The use of multiple X-ray or EUV photon pulses tuned to specific core resonances in the same FWM process is expected to enable the study of charge dynamics and correlations between target elements in complex samples. Indeed, over the last decades, short-wavelength nonlinear science has been the subject of many considerations and thorough theoretical evaluations [1–3], with the vision of directly accessing electronic coherences in physical and chemical processes. However, experimental implementations lag far behind. This is due to the difficulties of performing experiments where sequences of X-ray or EUV pulses are generated and controlled to a demanding level of accuracy in terms of parameters that include relative delay, incidence angle, photon energy, bandwidth, shot-to-shot stability and reproducibility, among others. At short wavelengths the requirements on some of these parameters, for example the pulse duration and time resolution, become even more stringent, since the dynamics of interest are often competing with relaxation channels acting on few-fs or even sub-fs timescales, such as Auger decay. Despite the great progress achieved over the last decade in the generation and control of EUV and X-ray pulses, reaching the required accuracy to carry out FWM experiments in such spectral ranges has proven to be practically challenging.

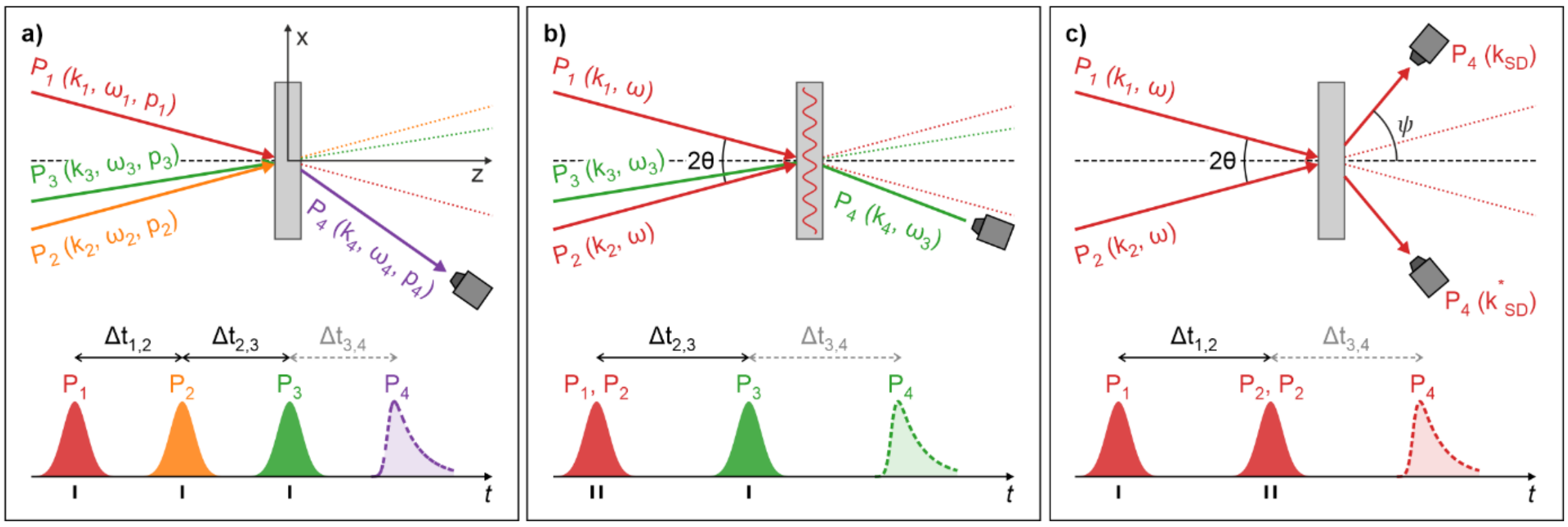

*Figure 1: a) Scheme of a general FWM interaction. Three beams with frequency $\omega_i$, polarization $p_i$ and momentum $k_i$ (i=1,2,3) interact at the sample to generate a fourth beam of frequency $\omega_4$ and polarization $p_4$ propagating along the direction defined by $k_4$. Colors indicate the frequency. All beams can reach the sample at different times: the time strips below each panel indicate their arrival time and the relative time delays, with Δti,j positive if pulse i arrives before pulse j; vertical ticks mark the field interactions of each pulse. $\Delta t_{3,4}$ (grey) is not resolved, and the detector integrates the intensity over it. b) Scheme of TG spectroscopy: here $P_1$ and $P_2$ have the same photon energy, are time coincident and create an interference pattern on the sample that effectively acts as a diffraction grating for $P_3$. c) Scheme of SD spectroscopy as the simplest non-collinear FWM interaction. Along $\overrightarrow{k_{SD}}$ $P_2$ acts twice, both as “excitation” and “probe” beam, so that $\Delta t_{2,3}=0$ and $\Delta t_{1,2}$ is the only delay. The conjugate direction $\overrightarrow{k^*_{SD}}$, where P1 acts twice, is also possible and is the one detected in the experiment reported here.*

In this context, EUV-driven TG spectroscopy was reported in 2015 [4] and is probably the only X-ray/EUV FWM process that has been successfully employed multiple times and in different contexts. Since then, the approach has been further developed to demonstrate [5,6] and exploit all-EUV TG [7,8], thanks to a dedicated instrument (TIMER) commissioned and now available at the FERMI FEL facility [9]. Moreover, TG spectroscopy was successfully demonstrated in the hard X-ray regime using different technical approaches [10,11].

Depicted in Fig. 1b), TG is a special FWM scheme where two of the beams have the same frequency $\omega_1 = \omega_2 = \omega$, are time-coincident ($\Delta t_{1,2} = 0$) and crossed at the sample at an angle $2\theta$, generating a spatially periodic excitation due to their interference. The associated modulation of the refractive index effectively acts as a diffraction grating for the third pulse of frequency $\omega_3$. The intensity of the diffracted beam integrated over $\Delta t_{3,4}$, as a function of the time delay $\Delta t_{2,3}$, encodes the time evolution of the excitations driven by the TG.

This scheme can be further simplified in the so-called self-diffraction (SD) scheme that, as shown in Fig. 1c), can be regarded as a degenerate case of TG [12,13]. Here, instead of an independent probe pulse, the electric field of one of the two pumps, for example $P_2$, interacts twice with the sample to generate the signal beam. In other words, the photons in $P_2$ are “self-diffracted” by the grating generated by $P_1$ and $P_2$ itself. Of the two possible first orders of diffraction, the positive one always satisfies the Bragg condition and co-propagates with the transmitted $P_1$, whereas the negative one is diffracted along a background-free direction $\overrightarrow{k_{SD}} = 2\overrightarrow{k_2} - \overrightarrow{k_1}$. A symmetric process with respect to the bisector of the crossing angle occurs when $P_1$ acts as the double-interacting electric field and the background-free signal propagates along $\overrightarrow{k^*_{SD}} = 2\overrightarrow{k_1} - \overrightarrow{k_2}$. The scattering angle $\psi$ is given by $\sin\psi = 3\sin\theta$, where $\theta$ is the signed incidence angle of the double-interacting beam. All angles are measured from the z-axis, normal to the sample and pointing along the beam propagation and are positive when the wavevector has a positive component along x (Fig. 1a). This diffraction angle is independent of the incident wavelength, facilitating the signal detection when the EUV photon energy is scanned. Such a simple geometry makes SD the easiest experimental scheme for non-collinear FWM spectroscopy. Indeed, the extension of SD to the spectroscopic investigation of M-edges of transition metals was recently demonstrated on Co using the TIMER instrument [14].

The SD geometry directly implies that neither of these signals ($\overrightarrow{k_{SD}}$ and $\overrightarrow{k_{SD}^*}$) can be phase matched, i.e. they do not strictly satisfy momentum conservation, resulting in a momentum mismatch along the z-direction $\Delta k_z(\theta) \approx nk[\cos\theta - \cos\psi] = nk[\cos\theta - \sqrt{1 - 9\sin^2\theta}]$, where refraction at the sample surface is neglected since the complex refractive index $n = 1 - \delta + i\beta \approx 1$ for EUV and X-ray light. For beams absorbed over a length $L_{\text{abs}} = \lambda/4\pi\beta$, the intensity of the SD signal from a sample of thickness $d$ depends on $\Delta k_z(\theta)$ as

$$I_{\text{SD}}(d) \propto \frac{e^{-d/L^*} - 2\cos(\Delta k_z d)\, e^{-d/2L^*} + 1}{(1/2L^*)^2 + (\Delta k_z)^2}\, e^{-d/(L_{\text{abs}}\cos\psi)}$$

where $1/L^* = (3/\cos\theta - 1/\cos\psi)/L_{\text{abs}}$ accounts for the attenuation of input and signal beams along their path [7]. In the absence of absorption, this reduces to $I_{\text{SD}} \propto d^2\text{sinc}^2(\Delta k_z d/2) = d^2\text{sinc}^2(d/L_C)$, with $L_C = 2/\Delta k_z(\theta)$ the coherence length of the process [15], and the relation $[\cos\theta - \sqrt{1 - 9\sin^2\theta}] = \frac{\lambda}{\pi nd}$ sets a maximum crossing angle for a given excitation wavelength and sample thickness. In the general case, the SD intensity is thus set by the interplay of three lengths: the sample thickness $d$, the absorption length and the coherence length, which at a given angle scales with the wavelength.

Beyond incident wavelength and crossing angle, another possible variable in the SD scheme, as shown in Fig. 1c), is the relative time delay $\Delta t_{1,2}$ between $P_1$ and $P_2$. Note that $\Delta t_{2,3}$ is intrinsically equal to zero due to the double interaction with one of the pulses and that the signal intensity is integrated on the detector over $\Delta t_{3,4}$. This configuration corresponds to the two-pulse photon-echo geometry, sometimes also called degenerate FWM in the semiconductor literature [16,17]. Additionally, the very same experimental scheme, albeit far away from any material resonance, is commonly used in the fs-laser community for pulse characterization [18].

In this paper we present the first attempt at performing time-resolved (tr-)SD at a core-hole resonance and contextualize the technique as a potential direct measurement of the coherence of core excitations, including core excitons, especially in combination with ultrashort (sub-fs) pulses in the soft and hard X-ray regime.

The experiment was performed at the TIMER instrument of the FERMI free electron laser.

The FEL wavelength was tuned from 22.6 to 24.0 nm, corresponding to harmonic 11 of the seed laser, with a full width at half maximum (FWHM) relative bandwidth in the 1.0 to $1.1 \times 10^{-3}$ range, and $1.7 \times 10^{-3}$ at 23.5 nm. The average intensity at each delay step drifted by 2 to 14% rms along the delay scans, with shot-to-shot fluctuations below 12% rms. The seed laser compressor was optimized for a wavelength of 260 nm, and its pulse duration ranged between 67 and 70 fs over the wavelength scan.

To tune the relative time delay $\Delta t_{1,2}$ smoothly, one of the two FEL beams, corresponding to $P_2$ in Fig. 1c), is directed through the EUV delay line typically used for the probe [7–9]. Zero delay was determined as the point of maximum signal for the first scan performed, with an uncertainty of about 5 fs. The delay line was equipped with multilayer mirrors designed for the Fe $M_{2,3}$ edge, with the maximum transmission centered at 22.8 nm (54 eV). The first beam, corresponding to $P_1$ in Fig. 1c), was incident on the sample at an angle $\theta_1 = -9.2°$, while the second was incident at $\theta_2 = 4.56°$. Thus, the overall crossing angle was $2\theta = 13.76°$, with the normal of the sample forming a $\theta_n = 2.32°$ angle with its bisector. The effects of this tilt on signal intensity are negligible, causing less than a 2% change to the wavevector mismatch. The two $\overrightarrow{k_{SD}}$ and $\overrightarrow{k_{SD}^*}$ directions are no longer symmetric and form respectively an angle of $\psi = 18.6°$ and $\psi^* = -23.5°$ with respect to the z-axis. The data presented in the following was acquired along $\overrightarrow{k_{SD}^*}$. Since the two beams are generated by wave front division beam splitting and are focused by curved mirrors, the finite crossing angle results in a pulse-front tilt of the same amount. As in the standard TIMER configuration, the beam in the probe branch ($P_2$) is truncated along y, while the one in the pump branch ($P_1$) is truncated along both x and y.

The investigated sample was a 20 nm thick Fe film, capped and seeded respectively with a 2 and 3 nm deposition of Ta. This stack was deposited in-house at the Max Born Institute on a 30 nm thick suspended SiN membrane, allowing for measurements in transmission geometry.

The two incident beams are focused at the sample plane to an estimated FWHM spot size of 200–250 μm. The FEL fluence at the sample was respectively 10 and 0.04 $mJ/cm^2$ for $P_1$ and $P_2$. Despite such an intensity imbalance, due to the transmission of the delay line, the modulation is still substantial. Indeed, a 1:100 intensity ratio between the interfering pulses turns into a 40% modulation and 1:250 results in about 25% [8]. The signal was integrated on a CCD (Princeton PI MTE) over 250 shots at a repetition rate of 50 Hz. To quantify the signal, the image is integrated over a region of interest that includes the whole SD spot, and the result is normalized by the cube of the FEL intensity to account for its fluctuations. The spectrum of the FEL pulses was recorded shot-by-shot by the PRESTO spectrometer [19].

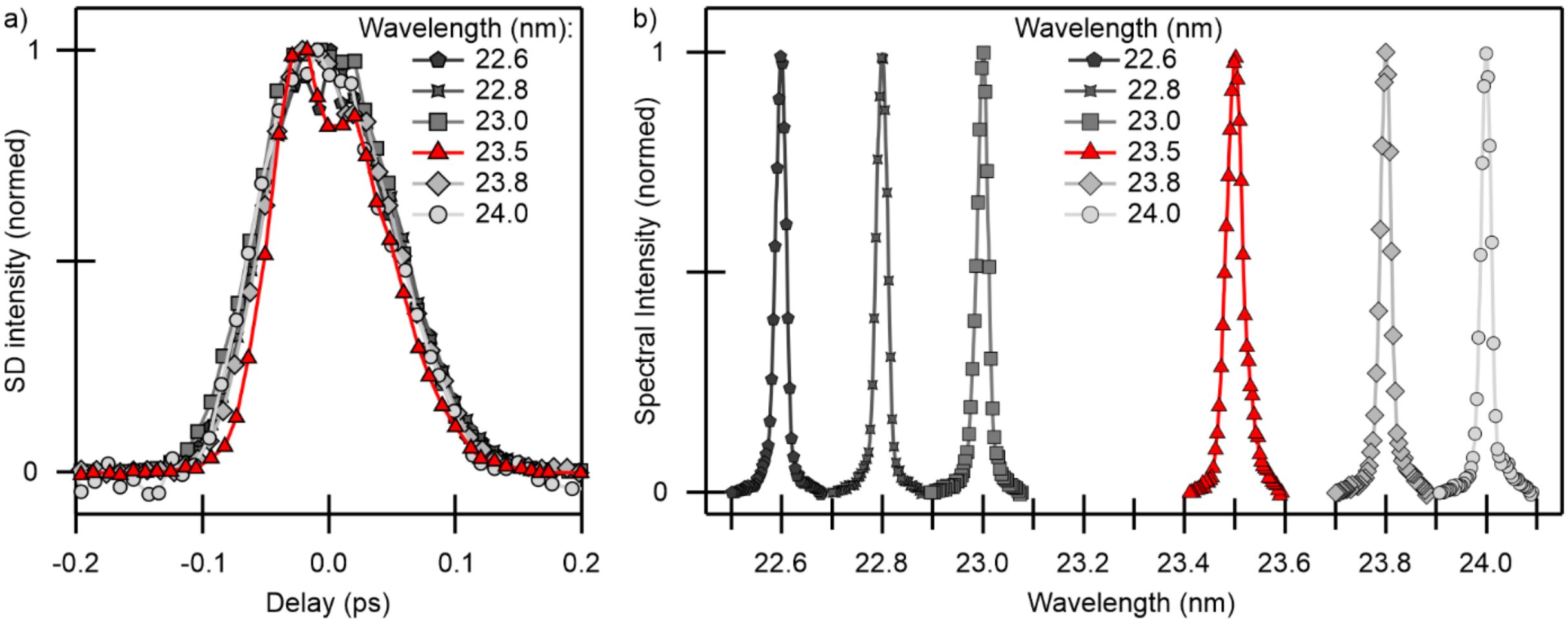

*Figure 2: (a) Time-resolved self-diffraction traces at different FEL wavelengths across the Fe $M_{2,3}$ edge. See text for discussion. (b) Corresponding FEL spectrum as measured by the PRESTO spectrometer.*

Figure 2a) shows tr-SD traces acquired at several wavelengths across the $M_{2,3}$ absorption edge of Fe, all normalized to the maximum, with $\Delta t_{1,2} > 0$ corresponding to $P_1$ arriving before $P_2$. All traces are asymmetric, with a steeper rise on the negative-delay side and a slower decay on the positive one. Additionally, they share a common envelope of ~125 fs FWHM except for the trace measured at 23.5 nm, in red, which exhibits a narrower FWHM of ~104 fs; all traces proved reproducible over different, non-consecutive scans.

Tr-SD is the convolution of a third-order pulse autocorrelation and the instrument response, the latter of purely geometric origin and common to all traces, modified by the sample's dynamical response. In the following we discuss their contributions to the signal intensity and shape separately.

The narrower FWHM measured at 23.5 nm can be ascribed to the broader spectral bandwidth shown in Fig. 2b), and thus directly to the pulse autocorrelation. Assuming Gaussian pulses, the time–bandwidth product gives transform-limited durations, i.e. lower bounds, of ~21 fs here and 30–36 fs for the other wavelengths. Such values agree well with the calculated FEL pulse duration for high-gain harmonic generation (HGHG) up-conversion of a ~68 fs seed at the $11^{th}$ harmonic, which ranges between ~20 and ~35 fs depending on the bunching regime [20]. The different behavior at 23.5 nm illustrates how sensitive tr-SD is to the FEL pulse properties, which must therefore be kept under control across the wavelength scan. Note that the pulse duration can account only for the width of the traces and not their shape, since the third-order autocorrelation of a smooth, symmetric pulse is itself symmetric with respect to the delay.

Thus, let us now discuss the origin of the asymmetry observed in the tr-SD traces.

One source of asymmetry is the non-collinear crossing geometry, in combination with the reflective split and delay setup. The resulting relative pulse-front tilting leads to a variable delay across the transverse coordinate (x) defined as $\Delta t' = \Delta t_{1,2} + \sigma x$, with $\sigma = (\sin \theta_2 - \sin \theta_1)/c \approx 0.8$ fs/μm, where the sign of $\sigma$ follows the same convention as for $\Delta t_{1,2}$. The detected signal is an average over the illuminated footprint. The weight of this average is the third-order local intensity product, whose width (in x) is a factor $\sqrt{3}$ smaller than the width D at the sample of the original beam from which the two beams are split. This corresponds to a delay spread $\mathrm{K}_f = (\mathrm{D}/\sqrt{3})|\sigma| \sim 200$ fs for D~400 μm. Moreover, since the splitting occurs well upstream of the focusing optics, the one-sided truncation of $P_{1,}$ which survives for $x<0$, is carried over to the focal plane. The resulting instrument response $\mathrm{K}(-\sigma x) \propto \exp[-4 \ln 2\, (-\sigma x/\mathrm{K}_f)^2]\, \mathrm{H}(-\sigma x)$, where H is the Heaviside function, is thus also asymmetric. In our experimental geometry, where $\sigma > 0$, it skews the trace towards positive delays and its width $\mathrm{K}_f/2 \sim 90 - 115$ fs is comparable to the autocorrelation itself.

The one-sided instrument response is, however, not the only possible source of asymmetry. We identify two further mechanisms that distinguish between the two signs of delay, which we refer to as the coherent and the accumulation mechanisms. As discussed in the following, both favor the same sign of $\Delta t_{1,2}$ and they both reverse it when the conjugate diffraction order ($\overrightarrow{k_{SD}}$) is detected, whereas the geometrical kernel, which is fixed by the incidence geometry alone, does not.

In the perturbative picture and neglecting multiple-quantum coherences, the SD process can be expanded in successive single field-matter interactions [21] and, for the signal to be emitted along $\overrightarrow{k_{SD}^*}$, only two orderings of the fields contribute: $E_1E_2^*E_1$ and $E_2^*E_1E_1$, shown respectively in Fig. 3a) and Fig. 3b) for three delta-like interactions at independent times. The first interaction drives an optical coherence (thick grey line) oscillating at the transition frequency, evolving with opposite phase depending on which field is involved ($E_1$ or $E_2$*), and decaying with the coherence time $T_{C.}$ The second interaction converts this coherence into a ground- or excited-state population, the latter relaxing with lifetime T. The third brings the system back into a coherent state that radiates the signal.

The coherent mechanism acts during the first and third intervals (sage background), and its effect on the signal depends on whether the transition is homogeneously or inhomogeneously broadened. In a purely homogeneous system, $T_C$ is set by the finite lifetime of the excited state and by the pure dephasing rate of the transition [22], and the signal decays with $\Delta t_{1,2}$ exponentially with rate $2/T_C$. With inhomogeneous broadening, instead, the macroscopic polarization is a sum over an ensemble of oscillators (thin grey lines), each with a slightly different transition frequency, distributed over a width $\delta\omega$. During $\Delta t_{1,2}$, an oscillator detuned by $\Delta\omega$ from the center of the distribution accumulates a phase $\pm\Delta\omega\Delta t_{1,2}$ and the ensemble drifts out of phase. When the first and the third interactions are driven by different fields, as in the $E_2^*E_1E_1$ sequence, the phase is flipped and the system regains coherence exactly after a time $\Delta t_{1,2}$, producing the so-called photon echo in the signal field, as depicted in Fig. 3b). Since the detector integrates the signal over time, this echo cannot be resolved, but it increases the decay rate, up to $4/T_C$ for $\delta\omega \gg 1/T_C$ and can displace the maximum of the trace away from $\Delta t_{1,2} = 0$.

For finite pulses, in either sequence, the duration of the first interval is controlled by the delay $\Delta t_{1,2.}$ In $E_1E_2^*E_1$ (Fig. 3c)), the interaction with $P_2$ occurs *between* the two interactions with $P_1$, so this sequence contributes only for delays within the pulse autocorrelation. In $E_2^*E_1E_1$ (Fig. 3d)), $P_2$ interacts *first, followed by* the double interaction with $P_1$. For $\Delta t_{1,2} > 0$, $P_1$ precedes $P_2$, and the signal is again confined to delays within the autocorrelation, as indicated by the dashed $P_2$. Instead, for $\Delta t_{1,2} < 0$ ($P_2$ precedes $P_1$), this sequence produces a signal as long as $|\Delta t_{1,2}| < T_C$. The tail of the trace is therefore one-sided, and its convolution with the finite pulses displaces the maximum towards $\Delta t_{1,2} < 0$, even in a homogeneous system.

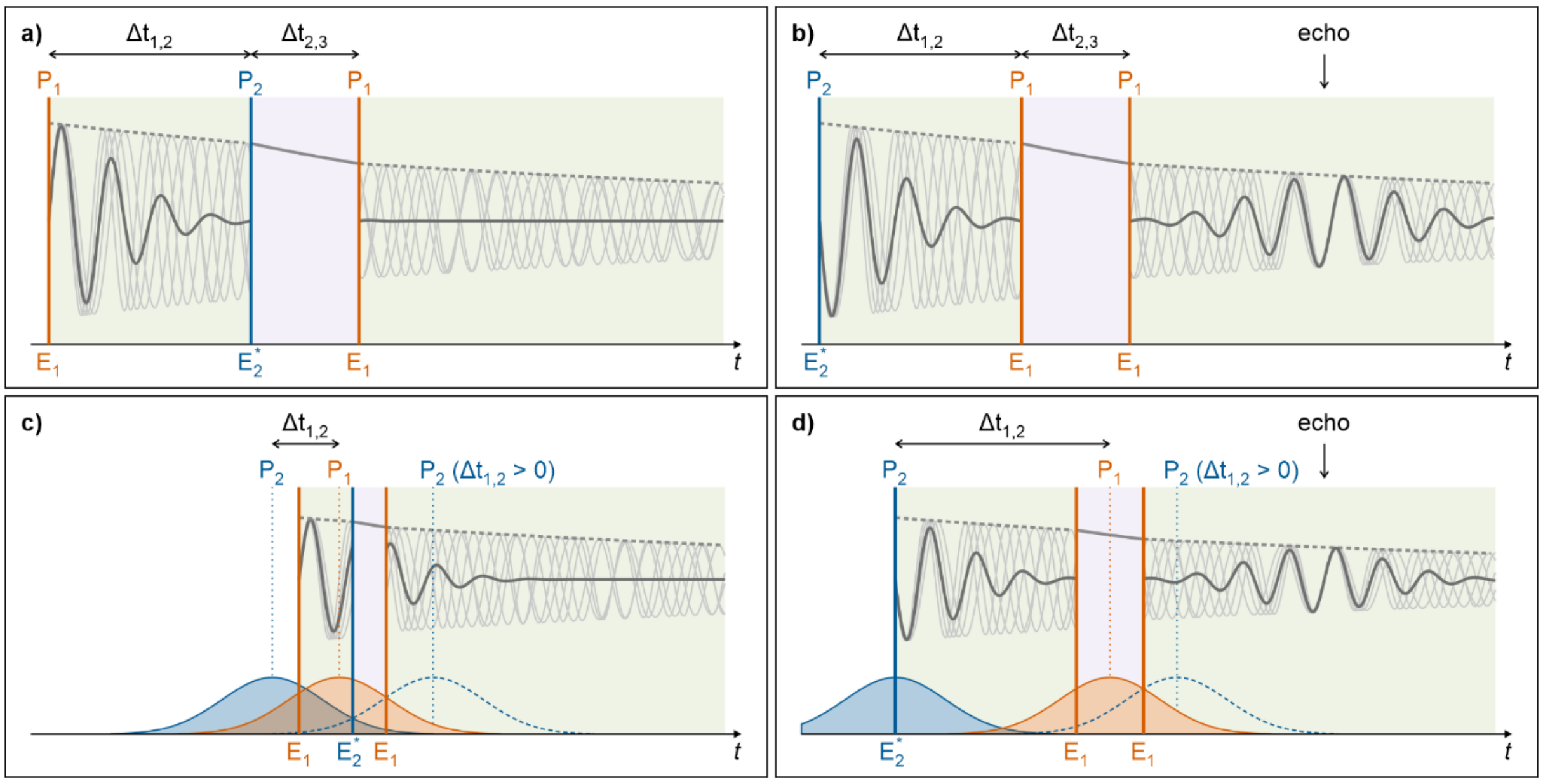

*Figure 3: Field sequences contributing to the signal along k*SD. (a) $E_1E_2^*E_1$ and (b) $E_2^*E_1E_1$ for delta-like interactions, indicating the three coherence (sage) and population (violet) intervals. Thin grey lines: individual oscillators of an inhomogeneously broadened ensemble; thick grey line: their sum, i.e. the macroscopic polarization; dashed/solid grey line: amplitude carried by each oscillator through the coherence and population intervals. In (b) the phase accumulated during $\Delta t_{1,2}$ is reversed after the third interaction, and the ensemble rephases (photon echo). See main text for discussion; (c), (d) same sequences as in (a) and (b) with finite-duration pulses, $P_1$ (vermilion) fixed at zero delay: in SD both $E_1$ interactions come from the same $P_1$ pulse. Dashed envelopes: $P_2$ at the opposite sign of the delay; note that for $\Delta t_{1,2} > 0$, $E_2^*E_1E_1$ survives only within the pulse overlap. Carrier frequency and time scales are not to scale.*

The accumulation mechanism arises because, in SD, excitation and diffraction are provided by the same pulse, and acts over the population interval, i.e. in the violet region between the second and third interactions, which is limited by the pulse duration $\Delta t_p$ (Fig. 3c) and 3d)). Its effect on the signal is thus set by T relative to $\Delta t_p$. Within the pulse autocorrelation, it also depends on $\Delta t_{1,2}$ through the position of $P_2$ relative to $P_1$. For $T > \Delta t_p$, the population survives over the whole envelope of $P_1$ and leads to a signal radiated by the part of the pulse that follows its creation. This part is largest when $P_2$ arrives before $P_1$ (solid $P_2$), and the maximum of the trace is therefore displaced towards $\Delta t_{1,2} < 0$. Beyond the autocorrelation, only $E_2^*E_1E_1$ contributes, the population interval does not depend on the delay, and thus the accumulation affects only the signal amplitude. For $T \ll \Delta t_p$, instead, the population decays within the pulse, and the effect vanishes. In the limit $T_C \ll \Delta t_p \ll T$, the two sequences become equivalent and the asymmetry is the accumulation effect discussed in third-order pulse autocorrelation [18].

Several processes determine the material response at a core edge and define $T_C$, T and $\delta\omega$. Multiple transitions coexist at a given edge and differ in their initial and final states. Spin-orbit and exchange interaction split the core level into discrete initial states [23]. From each of them, the excited electron reaches either a continuum of band-like final states or, when it remains bound to the core hole as an exciton, a discrete level that produces a spectral line with its own linewidth and central frequency [24]. The core hole is rapidly filled by Auger, Coster–Kronig and super-Coster–Kronig decay, which destroy any coherence involving the core-excited state. $T_C$ is therefore limited by the core-hole lifetime $T'$ (typically of the order of 1 fs), which sets a lower bound to the homogeneous width of every transition. Structural disorder and the continuum of final states, instead, spread the transition frequencies over a width $\delta\omega$ (inhomogeneous broadening). In a linear spectrum, $\delta\omega$ cannot be distinguished from the homogeneous width of each line, determined by $T_C$, and discrete transitions are not resolved when their widths overlap. In tr-SD, however, the two can be separated, since the echo reverses only the dephasing due to $\delta\omega$, provided it occurs faster than $T_C$. Thus, $T_C$ and $\delta\omega$ affect the decay of the signal and the displacement of its maximum differently. Discrete transitions within the pulse bandwidth, such as the spin-orbit components of the core level or a core exciton, are excited coherently from the same ground state, and the signal therefore oscillates with $\Delta t_{1,2}$ at their frequency difference, i.e. it shows quantum beats [25,26]. Finally, the filling of the core hole does not restore the ground state, since the Auger decay leaves excited electrons and holes in the valence band, as does direct above-bandgap excitation. The population lifetime T is thus set by the relaxation time of the valence-band electrons, $T_e$ (typically on the 100-fs scale), which is longer than $T'$ and in turn dominates the accumulation mechanism.

In summary, the asymmetry is affected by mechanisms of different physical origin: the geometrical kernel, which is defined by the experimental configuration, and the coherent and accumulation mechanisms, whose relative weight is set by the material response at a given wavelength, i.e. by TC, $\delta\omega$ and T relative to the pulse duration.

In addition to the asymmetry, all three mechanisms displace the maximum of the trace. However, these displacements cannot be quantified from the $\overrightarrow{k_{SD}^*}$ signal alone, due to the uncertainty in the zero delay, which was itself defined by the maximum of one of the traces. Detecting also the conjugate signal along $\overrightarrow{k_{SD}}$ would resolve this. Indeed, the midpoint between the maxima of the $\overrightarrow{k_{SD}^*}$ and $\overrightarrow{k_{SD}}$ signals identifies asymmetry sources that favor the same sign of delay and enter both signals identically, such as the geometrical kernel or any error in the assumed zero delay position. Half the separation of the maxima, instead, measures the reversing sources, i.e. the coherent and the accumulation mechanisms, with their contributions entangled. Disentangling them is not straightforward for a core-resonant experiment. In the optical regime, $T_C$ is typically comparable to or longer than $\Delta t_p$, while T is significantly longer than both, so that the accumulation remains confined within the pulse envelope and depends only on the pulse shape, while the coherent contribution extends beyond it as a decay set by $T_C$ [18,22]. Here, all timescales are comparable, and establishing the relative weight of the two mechanisms requires combining measurements across the resonance with well-characterized pulses shorter than $T_C$ and a model of the third-order response of the material.

The relative weight of the two mechanisms should depend on the photon energy across the resonance. Indeed, the coherent mechanism requires the excitation of core transitions and is therefore expected to be strongly enhanced at resonance, whereas the accumulation is present at any wavelength, since the electrons and holes that set T should relax in the same way whether created by Auger decay or by direct excitation. Away from the resonance, the displacement would thus be due to the accumulation alone, while at resonance we expect the coherent mechanism to dominate. Comparing the half-separation of the conjugate maxima across the edge, at constant pulse duration, could therefore separate the coherent contribution from the accumulation. When the accumulation is negligible, the half-separation is set by the coherent mechanism alone and gives access to the photon echo peak shift, in analogy with the three-pulse implementation commonly used at optical wavelengths [27]. For finite pulses, it also includes the displacement caused by the homogeneous decay, which depends only on $T_C$ and on the pulse duration. Since core-hole dynamics occur on fs to sub-fs timescales, accessing the coherent contribution also requires a substantial reduction of the pulse duration. Pulses shorter than $T_C$ would resolve the decay of the signal with $\Delta t_{1,2}$, which directly measures the homogeneous width of the transition, bounded by the core-hole lifetime $T'$. Together with this decay, the coherent contribution would then give both $T_C$ and $\delta\omega$ through a model of the third-order response of the material computed for well-characterized pulses, which a linear absorption spectrum cannot do. Finally, spectrally resolving the SD signal would add the emission frequency as a further variable, so that the contributions of discrete lines and of continuum states appear as distinct maxima in the spectrum of the diffracted signal, and this separation could be carried out for each of them [17]. This would bring tr-SD a step closer to a two-dimensional spectroscopy of core resonances [28].

Note that separating the filling of the core hole from pure dephasing, as well as measuring T, requires an additional tunable delay $\Delta t_{2,3}$ to scan over the population interval, as in Fig. 3a) and b). Along $\Delta t_{2,3}$, pure dephasing does not contribute, and the signal decays with $T'$ and $T_e$. The comparison with $T_C$ would then isolate the pure dephasing term. This calls for a full three-pulse EUV photon-echo experiment in a TG geometry, scanning the delay $\Delta t_{1,2}$ between the two pulses that generate the grating at each delay $\Delta t_{2,3}$ of the diffracted pulse.

Our experiment also highlights the requirements on the setup and the source needed to isolate the material response. First, both conjugate directions need to be measured and, since the ratio of the two signals scales as $I_2/I_1$, the fluences of the two beams need to be controlled independently. Moreover, the incident fluences and the pulse duration should remain constant along the scan and, ideally, be known on a shot-to-shot basis; and the spot profiles at the sample plane, which define the geometrical kernel, should be characterized at each photon energy. Finally, an ideal setup would compensate the pulse-front tilt, thus removing the effects of the kernel and improving the time resolution, and would use pulses as short as possible.

Pulses considerably shorter than those employed here are already available: at FERMI, superradiant operation delivers durations down to a few fs, albeit with limited tunability [29,30], while attosecond pulses, which would bring the temporal resolution well below the core-hole lifetime of most elements, are now routinely produced in both the soft and the hard X-ray regime [31–34].

Nevertheless, extending tr-SD to shorter pulses and to soft and hard X-ray wavelengths is subject to several constraints. First, the crossing angle is bounded from above by the finite temporal overlap of the two beams: in a non-collinear geometry, because of the pulse-front tilt, this extends over a transverse region $L_{int} = c\Delta t_p/\tan\theta$ [7,8], which has to be at least as large as the illuminated spot to not degrade the time resolution. A second bound comes from phase matching, which restricts the depth over which the signal builds up constructively to $L_C$. The latter condition becomes more stringent as the wavelength decreases, whereas the first becomes restrictive in the attosecond regime, and calls for the use of diffractive optical elements to compensate for the pulse-front tilt [35]. Finally, absorption acts on the same interaction depth through $L_{abs}$, which, unlike the previous two, is fixed by the optical constants at the resonance and not by the geometry. This has a direct consequence on the efficiency of the SD process [7], since the quadratic dependence on sample thickness is cut off by the shorter of $L_{abs}$ and $L_C$, which in turn sets the optimal sample thickness and the maximum attainable signal. Note that their hierarchy is not fixed. At the Fe M edge absorption dominates by a wide margin, with $L_{abs}$ of a few tens of nm against a coherence length several times longer, and the crossing angle is limited only by the geometrical bound discussed above. At the K edge of the same element the absorption index $\beta$ is about four orders of magnitude smaller, while the wavelength is about two orders of magnitude shorter: $L_{abs}$ grows to a few μm while $L_C$ becomes smaller than it already at crossing angles of a few tenths of a degree, so that phase matching sets both the useful depth and the maximum crossing angle. The feasibility of tr-SD at a given edge therefore depends on its optical constants and cannot be extrapolated from the M edge case discussed here. In the hard X-ray regime, a recently developed mirror-based setup establishes the technical prerequisites for this kind of experiment [11]. In addition, the Bragg geometry employed there can naturally provide a reference field for heterodyne detection. This would make the detected intensity linear rather than quadratic in the refractive-index modulation $\Delta n$, thus strongly mitigating the potential issue of low efficiency due to wavevector mismatch.

In conclusion, time-resolved EUV SD extends to core resonances the simplest scheme of coherent nonlinear spectroscopy in a non-collinear geometry, in which the delay between two pulses directly probes the coherence of the excited transitions. Our measurements at the Fe $M_{2,3}$ edge show that such an experiment is feasible with current FEL setups. The measured traces are dominated by the pulse autocorrelation; however, we discussed how their asymmetry, produced by the coherent and accumulation mechanisms, could provide sensitivity to the material response and what is required to turn this sensitivity into a measurement. Detecting both conjugate directions would remove the geometrical and zero-delay contributions to the signal, leaving only the displacement due to the two mechanisms, which could be separated by comparing measurements across the resonance, with pulses shorter than $T_C$ and a model of the third-order response. Moreover, the additional delay $\Delta t_{2,3}$ available in a three-pulse scheme would allow separating the core-hole decay from pure dephasing. None of these steps requires substantially new experimental efforts, since the necessary pulses and geometries are already available or under development, while the efficiency constraints discussed above could be assessed edge by edge from the optical constants. Resonant X-ray photon echo experiments, in both their two- and three-pulse implementations, are therefore within reach and would make it possible to distinguish homogeneous and inhomogeneous dephasing at a core resonance, a capability precluded in linear experiments, giving direct experimental access to the coherence of core excitations, including core excitons.